# High-resolution transmission electron microscopy of a self-rolled germanium membrane formed by proton ion-cut

ChienHsu Chen[a,*], Chien-Ping Lee[b]

[a] Accelerator Laboratory, Nuclear Science and Technology Development Center, National Tsing Hua University, Hsinchu, Taiwan

[b] Department of Electronics Engineering, National Chiao Tung University, Hsinchu, Taiwan

* Corresponding author. E-mail: achchen@mx.nthu.edu.tw

## Abstract

Proton ion-cut enables self-rolling of germanium (Ge) membranes released directly from single-crystalline wafers. Here we report transmission electron microscopy (TEM) of an elemental Ge microtube prepared by adhesive-supported mechanical thinning. Storage of proton-implanted wafers in air near 25 °C for more than one year favored long, large-diameter tubes. The tubes recoiled after partial unrolling with tweezers without visible fracture. Two-stage adhesive mounting and water-assisted mechanical polishing enabled cross-sectional characterization. Low-magnification TEM reveals the incomplete annular wall and hollow lumen of the prepared microtube. High-resolution TEM (HRTEM) from eleven fields of the same tube reveals multidirectional lattice fringes, with 33 paired periods spanning 0.280–0.342 nm. Directed reciprocal-vector angles of 109.7–110.5° and closure residuals up to 1.2% are consistent with a Ge $\langle 110 \rangle$ projection; selected-area diffraction exhibits compatible geometry. Across the eleven fields, a 4.7% common variation in apparent lattice period is accompanied by directional residuals of at most 0.59%. These multiscale observations demonstrate the successful formation of a self-rolled Ge microtube from a single-crystalline membrane and the retention of crystalline order in the examined wall regions, providing structural evidence for proton-ion-cut curved semiconductor films.

## 1. Introduction

Self-rolled semiconductor membranes combine crystalline thin films with three-dimensional architectures, offering opportunities in curved electronics, optoelectronics and microstructures [1,2]. Conventional rolling routes often employ a strained bilayer or an external stressor. Proton implantation followed by thermal release provides a direct route to elemental Ge microtubes from a bare single-crystalline wafer [1].

Germanium tubular nanostructures have been prepared by templated growth and hydrothermal synthesis [3–5]. Strain-driven Ge structures employing additional materials and rolled GeSn/Ge heteromembranes have also been investigated for electronic and optical applications [6,7]. The elemental Ge membrane considered here is instead released from the parent single crystal by proton ion-cut, without a deposited stressor.

The fabrication and morphology of these Ge microtubes were established previously by optical microscopy, scanning electron microscopy (SEM) and Raman spectroscopy [1]. Here we extend that work to the lattice scale. Cross-sectional TEM reveals the surviving annular geometry of the mechanically thinned tube; high-resolution TEM (HRTEM), Fourier analysis and electron diffraction characterize the crystalline structure of its wall. The preparation of the hollow membrane itself is central to obtaining this structural information.

## 2. Materials and methods

### 2.1. Proton implantation and microtube formation

The fabrication route follows Ref. [1], in which n-type single-crystalline Ge(001) wafers were implanted with 100 keV protons at a fluence of $1 \times 10^{17}$ $cm^{-2}$ near room temperature. The established process includes dilute HCl treatment and thermal release by annealing at 280 °C for 30 min. The previously reported representative wall thickness and tube diameter were approximately 0.85 µm and 300 µm, respectively.

The proton-implanted wafers used to obtain large, stable microtubes were stored in ambient air at approximately 25 °C for more than one year, typically one to two years, before thermal release. Comparative fabrication trials showed that wafers with shorter storage times tended to form small, fragmented rolled structures, whereas prolonged storage favored longer tubes of larger diameter. This empirical observation guided the selection of the implanted wafers for TEM specimen preparation.

### 2.2. Cross-sectional TEM specimen preparation

The self-rolled Ge microtube was attached to a Si wafer using an adhesive and subsequently encapsulated by a second application of adhesive to support the thin curved wall during polishing. An experienced technician performed water-assisted manual mechanical polishing. The successful preparation used mechanical thinning rather than focused ion beam processing or ion milling. Several attempts were required to obtain the electron-transparent specimen. The preparation sequence is illustrated in Fig. S3.

The investigator identifies all eleven HRTEM fields as originating from the same previously rolled Ge microtube. The preparation and common specimen identity are based on firsthand recollection of the experiment. Figure 1c identifies the approximate sampling region on the mechanically thinned wall, adjacent to the Si supporting wafer. The TEM operated at 200 kV; the HRTEM images have a nominal magnification of 500,000×, a size of 2048 × 2048 pixels and a nominal pixel spacing of 0.0202 nm.

### 2.3. Lattice and reciprocal-space analysis

Two representative 512 × 512-pixel regions, each approximately 10.3 nm wide, were selected for HRTEM presentation. The images are displayed using a linear grayscale stretch of the measured intensities. Their Fourier transforms were calculated after mean subtraction and application of a separable Hann window. Peak positions were refined by local centroids within three directional sectors.

Six measured Fourier spots were available for each of the eleven fields. Opposite spots were paired to obtain three apparent lattice periods, A, B and C. Reciprocal vectors were calculated from the measured reciprocal radii and azimuths using half the difference of the opposite vectors. We evaluated the directed A–C angle and the relative vector-closure residual $\varepsilon = |gA + gC - gB|/|gB|$. The field labels denote the sequence of image acquisition.

## 3. Results and discussion

### 3.1. Post-implantation aging and film release

An important feature of the fabrication process was the extended storage of the proton-implanted Ge prior to thermal release. Shorter storage favored small, fragmented rolled films; storage for more than one year at ambient temperature favored extended microtubes with sufficient dimensions and mechanical integrity for handling. This behavior suggests a role for the evolution of the implanted damage layer before annealing.

Proton implantation creates defect complexes and planar defects that participate in microcrack nucleation and growth in Ge [8,9]. For a thermally activated process, the rate constant is described by the Arrhenius law

$$k(T) = k_0 \exp[-E_a/(k_B T)], \quad (1)$$

where $E_a$ is the activation energy, $k_B$ the Boltzmann constant and $T$ the absolute temperature. The characteristic time for an activated reaction scales as

$$\tau(T) = \tau_0 \exp[E_a/(k_B T)]. \quad (2)$$

At approximately 298 K, the rate of an activated process can be small, but the accumulated kinetic exposure increases with storage time. Thus, prolonged storage may permit slow redistribution of hydrogen and rearrangement of implantation-induced defects prior to annealing. Pyke et al. systematically measured the temperature dependence of blister formation in H-implanted Ge between 300 and 600 °C and found Arrhenius behavior [10]. Together with studies of hydrogen-induced Ge platelets and exfoliation [8,9], this provides a physical basis for considering activated defect evolution in the present process. The observed transition from fragmented films to larger tubes is consistent with a more continuous cleavage layer developing before release, while the final curvature may also depend on the residual strain distribution. Here the storage dependence is an empirical fabrication observation; the Arrhenius relation describes a plausible kinetic interpretation of the long ambient-temperature timescale.

### 3.2. Cross-sectional morphology and structural integrity

The SEM image in Fig. 1a shows the open end and overlapping turns of the self-rolled Ge membrane. After adhesive mounting and mechanical polishing, an incomplete annular cross section with a large hollow lumen remains visible (Fig. 1b,c). The Si supporting wafer forms the banded region beneath the tube. The surrounding whisker-like features are identified by the investigator as adhesive residue bearing mechanical polishing marks. Figure 1c marks the approximate Ge-wall region selected for HRTEM near the Si support. The annular TEM morphology connects the mechanically prepared specimen with the rolled-film architecture observed by SEM.

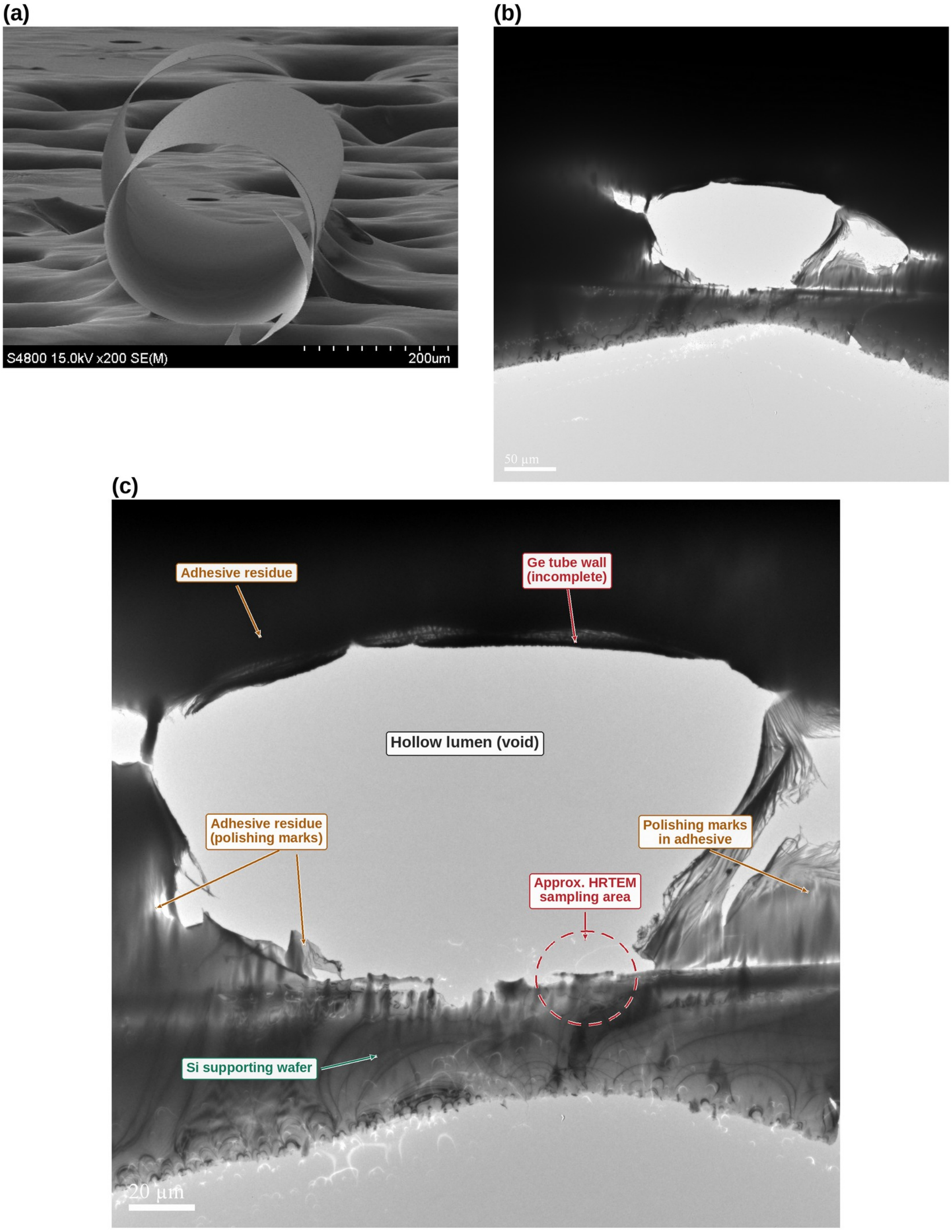

Fig. 1. Morphology and cross-sectional preparation of the self-rolled Ge membrane. (a) SEM showing an open end and overlapping turns (200 µm scale). (b) Low-magnification TEM of the incomplete annular cross section (50 µm). (c) Annotated TEM showing the Ge wall, hollow lumen, adhesive residue and polishing marks, Si supporting wafer, and approximate HRTEM sampling region (dashed ellipse; 20 µm). The region labels are based on the investigator’s identification.

The cross-sectional TEM overview (Fig. 2a) and additional images (Fig. S4) exhibit extended, smoothly curved bands of contrast. Such features are compatible with bending-related diffraction contrast and local thickness variations in a mechanically thinned crystalline foil [11]. The banded support in Fig. 1b,c belongs to the Si wafer. The Ge-wall structure is characterized directly by the HRTEM and reciprocal-space measurements below.

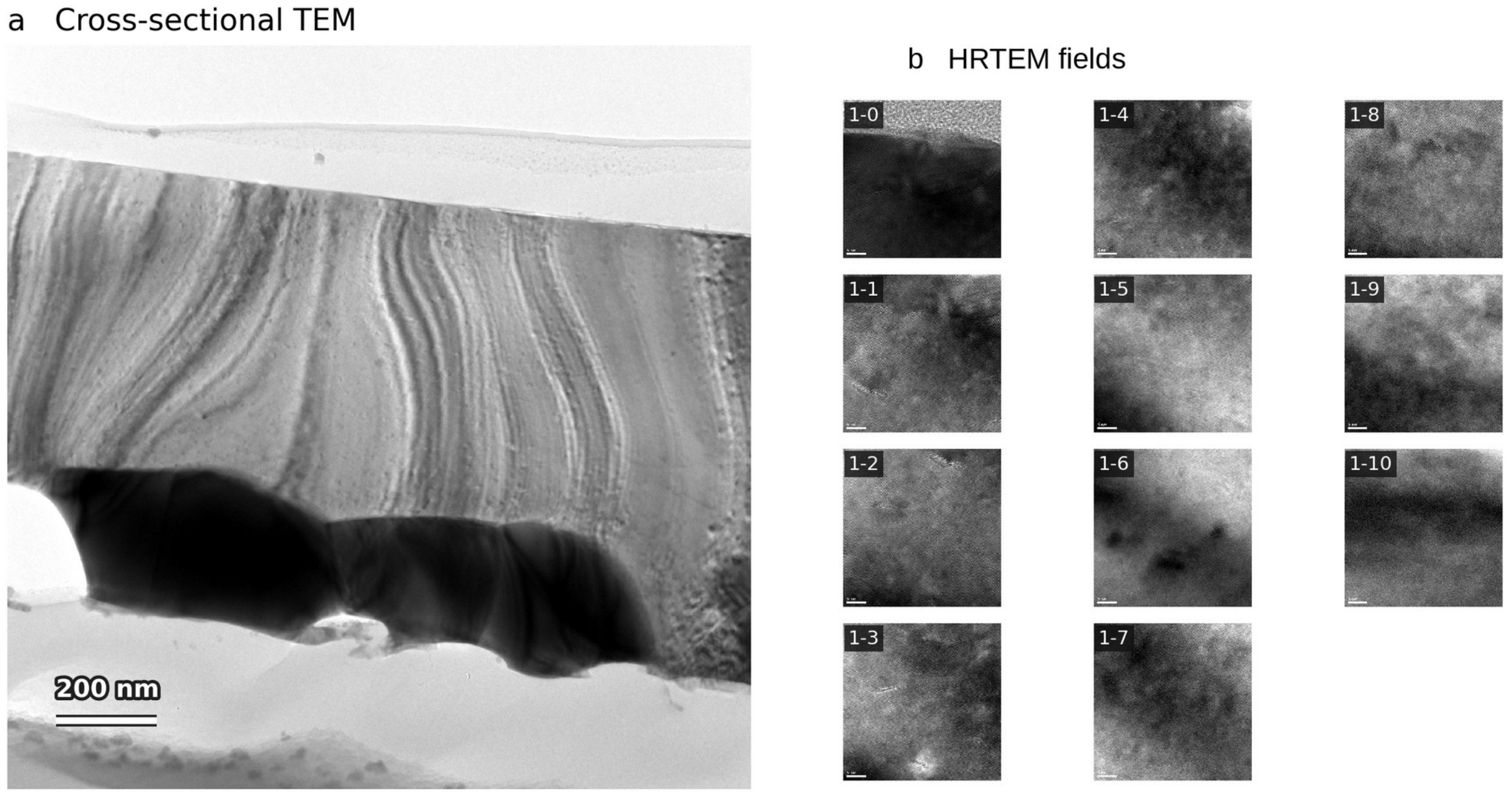

Fig. 2. Cross-sectional TEM and HRTEM field overview. (a) Cross-sectional image showing extended curved contrast bands (200 nm scale bar). (b) Eleven HRTEM fields acquired from the same prepared Ge microtube, arranged in acquisition order.

The free-standing Ge microtubes also exhibited mechanical compliance during handling. They could be picked up with tweezers and partially unrolled without visible fracture. Upon release, the membranes spontaneously returned to their rolled configuration, indicating a reversible bending response. This behavior is consistent with the ability of thin membranes to undergo large changes in curvature at relatively small bending strains. Such flexibility during handling is distinct from the need to support the tube wall during mechanical thinning for TEM.

### 3.3. Crystal structure of the self-rolled membrane

The HRTEM images in Fig. 3 reveal intersecting lattice fringes within the Ge wall. Their Fourier transforms (Fig. 4) exhibit three families of reciprocal-space maxima. The apparent periods in the two representative regions are 0.317, 0.282 and 0.327 nm, and 0.325, 0.284 and 0.334 nm, respectively. The local periods agree with the corresponding full-field values to within approximately 1%, including the translated-window comparison (Fig. S6). The directed A–C angles are 109.5° and 110.2°, with vector-closure residuals of approximately 1.3% in each region.

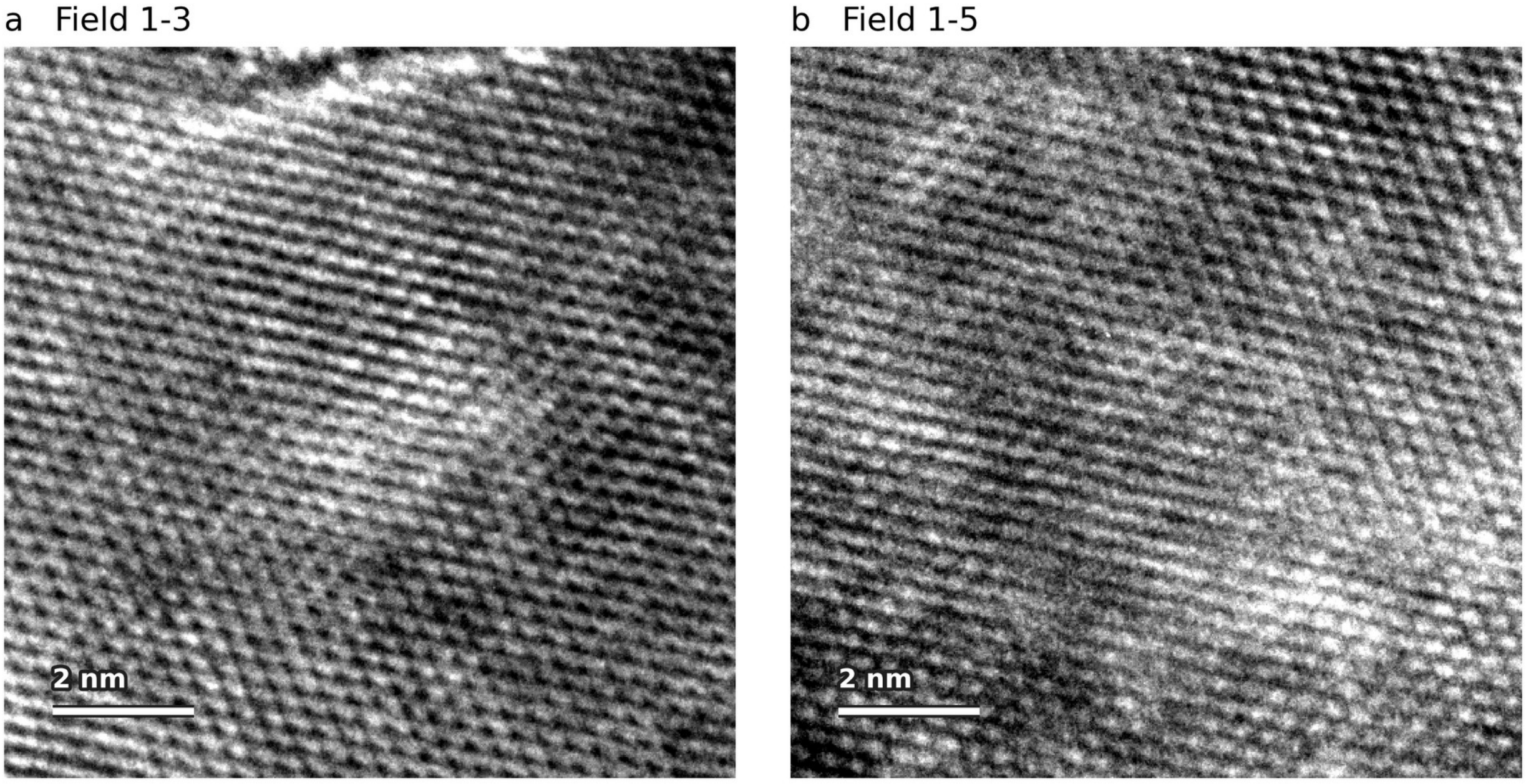

Fig. 3. HRTEM images of the self-rolled Ge membrane. (a,b) Representative local regions of fields 1-3 and 1-5. Each displayed region is approximately 10.3 nm wide. Scale bars: 2 nm. Fig. S1 shows the eleven HRTEM fields.

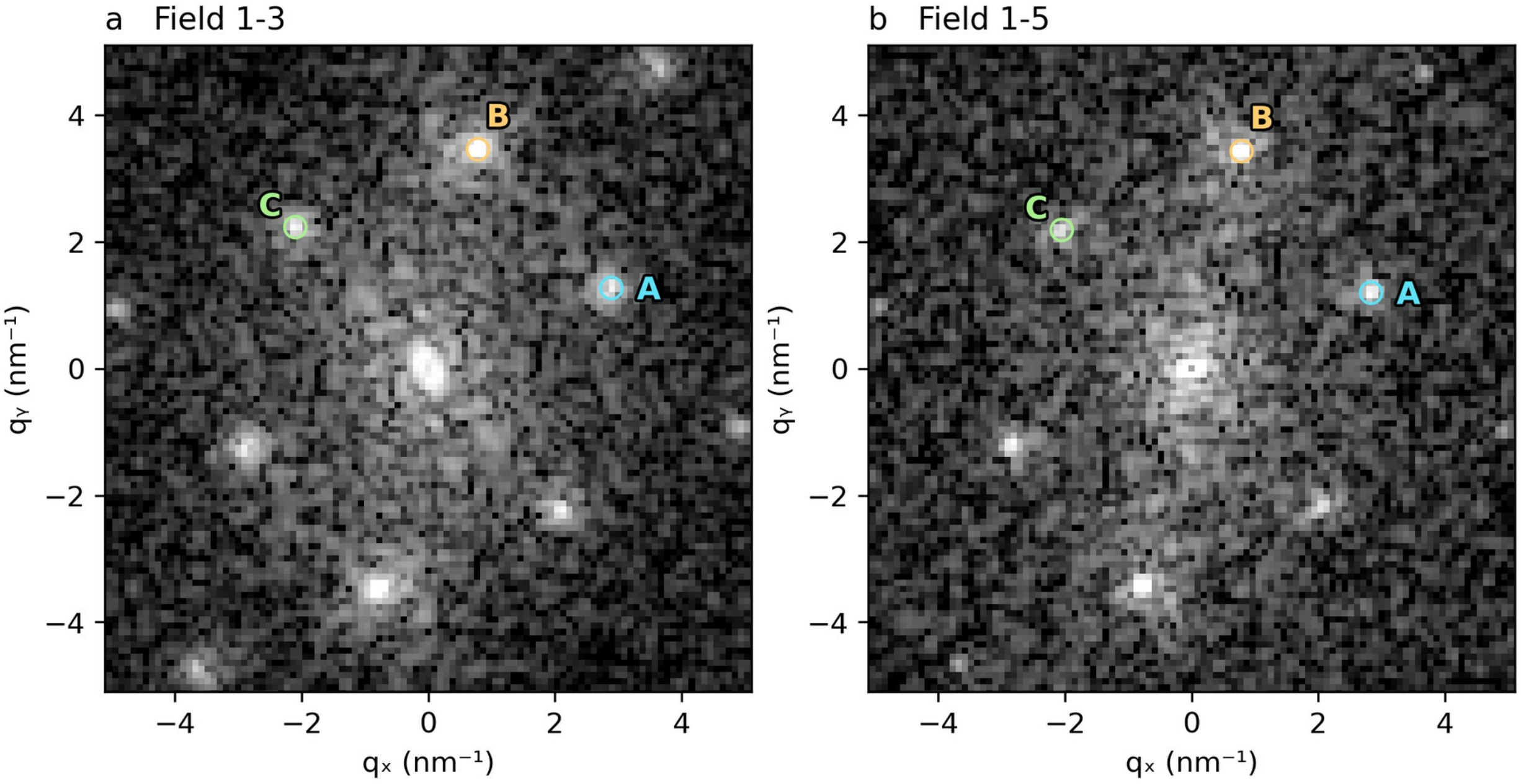

Fig. 4. Fourier transforms of the HRTEM regions in Fig. 3. A, B and C denote the measured reciprocal directions. The displayed contrast represents log(1 + Fourier modulus), with reciprocal-space coordinates in $nm^{-1}$.

Table 1 summarizes 33 paired periods from the eleven HRTEM fields. The periods span 0.280–0.342 nm; directed angles range from 109.7 to 110.5°, and vector-closure residuals range from 0.075% to 1.2%. These measurements reveal closely related lattice geometries across multiple regions of the same microtube.

Table 1. Apparent lattice periods, directed A–C angle and relative vector-closure residual ε in the eleven HRTEM fields.

| Field | A (nm) | B (nm) | C (nm) | A–C (°) | ε (%) |
| --- | --- | --- | --- | --- | --- |
| 1-0 | 0.317 | 0.281 | 0.326 | 110.5 | 0.8 |
| 1-1 | 0.317 | 0.282 | 0.326 | 110.4 | 0.41 |
| 1-2 | 0.320 | 0.280 | 0.328 | 110.2 | 0.95 |
| 1-3 | 0.317 | 0.283 | 0.328 | 109.8 | 1 |
| 1-4 | 0.319 | 0.283 | 0.331 | 109.7 | 1.2 |
| 1-5 | 0.323 | 0.284 | 0.331 | 109.7 | 0.25 |
| 1-6 | 0.328 | 0.288 | 0.336 | 110.5 | 1.1 |
| 1-7 | 0.325 | 0.288 | 0.335 | 110.1 | 0.075 |
| 1-8 | 0.325 | 0.286 | 0.334 | 110.2 | 0.32 |
| 1-9 | 0.330 | 0.291 | 0.339 | 109.9 | 0.1 |
| 1-10 | 0.333 | 0.293 | 0.342 | 110.4 | 0.97 |

For diamond-cubic Ge with a lattice parameter of approximately 0.566 nm, the {111} spacing is 0.327 nm and the 002-like spatial period is 0.283 nm. A compatible [110] projection assigns $gA = (1, -1, 1)$, $gC = (-1, 1, 1)$ and $gB = (0, 0, 2)$, with an ideal directed angle of 109.5°. The measured period ratios $dA/dC$ = 0.963–0.978 and $dB/\sqrt{(dA\ dC)}$ = 0.865–0.876 are close to the ideal values of 1 and 0.866, respectively. The 002 spatial frequency is interpreted in the context of dynamical scattering and image formation, since 002 is kinematically forbidden for ideal diamond-cubic Ge.

The selected-area diffraction pattern (Fig. S2) exhibits discrete spots with a paired angle of 109.9° and a closure residual of 0.45%. This pattern provides complementary support for the candidate Ge ⟨110⟩ geometry. Taken together, the HRTEM images, measured lattice periods and reciprocal-space geometry demonstrate retained crystalline lattice order consistent with single-crystal Ge in the observed regions of the self-rolled membrane.

### 3.4. Relative lattice geometry across the microtube

The apparent lattice periods vary together across the eleven HRTEM fields. To compare their relative geometry, the logarithmic period change for field i and direction j is defined using the first field as a reference:

$$L_{ij} = \ln(d_{ij}/d_{0j}), \quad c_i = (L_iA + L_iB + L_iC)/3. \quad (3)$$

The directional residual is $r_{ij} = L_{ij} - c_i$. Figure 5 presents the common scale change, $100[\exp(c_i) - 1]$, and the directional residuals, $100[\exp(r_{ij}) - 1]$, as percentages.

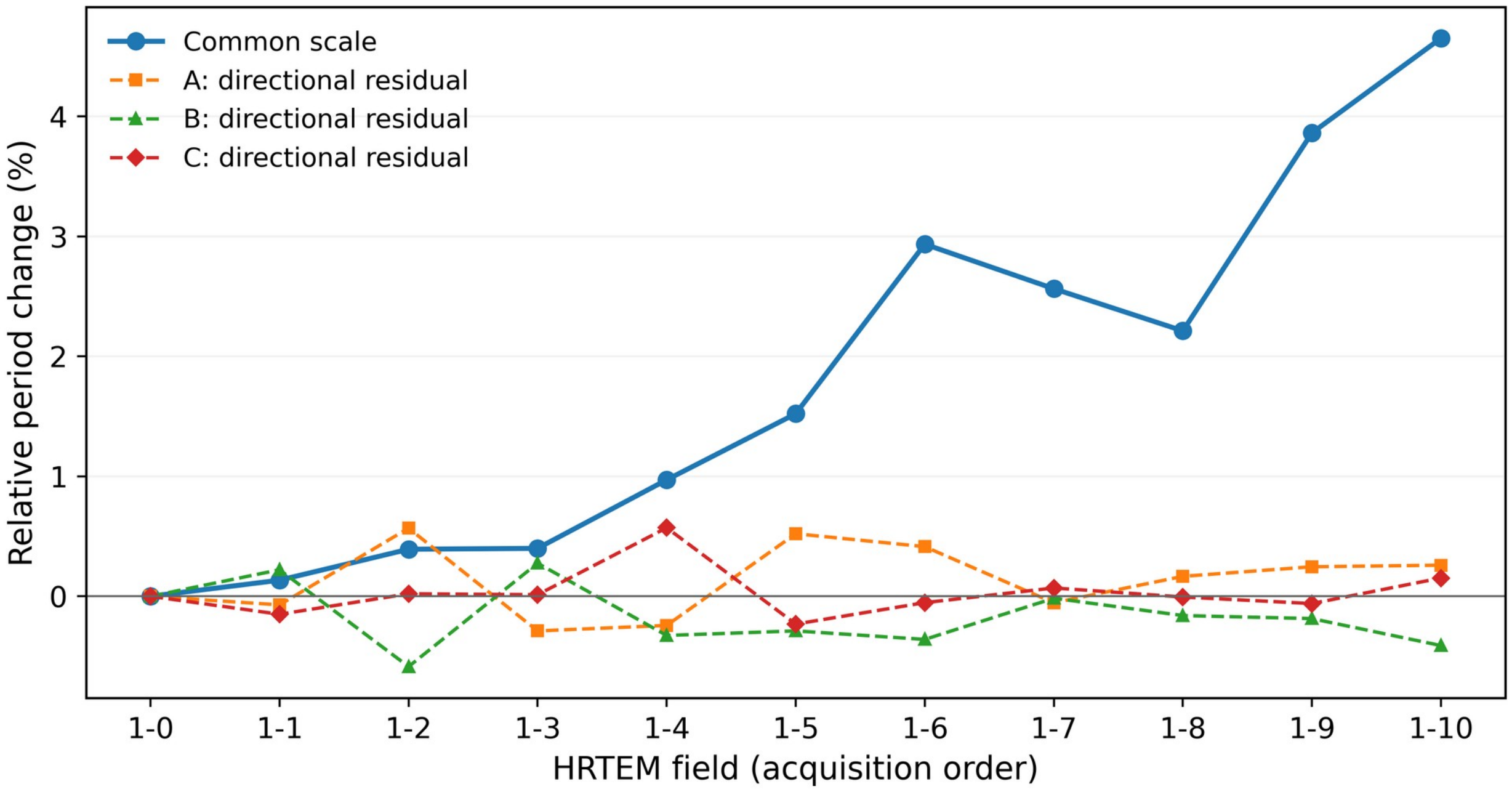

Fig. 5. Common scale change and directional residuals of the apparent lattice periods in the eleven HRTEM fields, relative to the first field. The horizontal axis follows image acquisition order.

The common scale increases by 4.7% between the first and last fields, whereas the absolute directional residuals are at most 0.59%. Approximately 99% of the squared logarithmic changes resides in the common component. Thus, the relative lattice geometry is substantially more stable than the apparent absolute periods. Because the common scale incorporates magnification and imaging contributions together with any physical period changes, it is treated as an apparent scale variation. The close agreement of relative periods and reciprocal-space geometry supports the structural retention of the crystalline Ge membrane after rolling.

## 4. Conclusions

Self-rolled Ge microtubes were formed directly from single-crystalline Ge wafers by proton ion-cut. Prolonged ambient storage of the implanted wafers favored long, large-diameter tubes, and two-stage adhesive mounting with water-assisted mechanical polishing enabled TEM characterization of the hollow membrane. The free-standing microtubes could be partially unrolled with tweezers and spontaneously recoiled on release without visible fracture, revealing a reversible mechanical response. The surviving annular cross section provides direct morphological evidence of the prepared microtube. HRTEM of eleven fields from one tube reveals well-defined crystalline lattice fringes; the measured periods, reciprocal-vector angles and selected-area diffraction are consistent with a Ge $\langle 110 \rangle$ projection. The relative lattice geometry remains closely similar across the observed fields. These results demonstrate the successful fabrication of a self-rolled microtube from a single-crystalline Ge membrane and directly confirm the retention of crystalline lattice order in its examined wall regions. Proton ion-cut therefore offers a route to mechanically compliant, curved crystalline semiconductor membranes.

## Funding

This research received no specific grant from funding agencies in the public, commercial, or not-for-profit sectors.

## Data availability

The numerical data supporting the results are provided as supplementary data. The original microscopy data may be requested from the corresponding author, subject to applicable access and reuse permissions.

## Declaration of generative AI and AI-assisted technologies in the manuscript preparation process

ChatGPT and Codex were used to assist with language editing, manuscript organization, numerical-analysis scripts and figure annotation. The numerical results were derived from the experimental measurements, and the microscopy figures use the original images with conventional display and annotation. The authors take responsibility for the final content of the publication.